# A Trust Map for AI

## Approaching Trustworthy AI as a Socio-Technical Research Practice

Laura Fichtner*
University of Maryland
Institute for Trustworthy AI in Law and Society
College Park, MD, USA
https://orcid.org/0009-0001-2653-7338
*Corresponding author: fichtner@umd.edu

Katie Shilton
University of Maryland
Institute for Trustworthy AI in Law and Society
College Park, MD, USA
https://orcid.org/0009-0001-2653-7338

## ABSTRACT

Whether and when to trust AI is a central topic of public debate worldwide. Researchers and legislators are devoting significant efforts to making AI more trustworthy, with varying success. “Trustworthy AI” lacks a shared definition and faces significant conceptual and societal challenges. So how can we make the goal of “trustworthiness” both productive and accountable for AI research? In our paper, we review the current debate around trustworthy AI and explore research on trust and trustworthiness that has highlighted their relational, normative, and affective character. Based on this review, we propose approaching trustworthy AI as the socio-technical practice of assessing and designing relationships of trust and control that form around AI technologies. This approach extends existing approaches to trustworthy AI by emphasizing that trustworthiness is not only perceptual and contextual but also created through interactions that take place within social relations. Informed by contemporary trustworthy AI projects, we conceptualize a trust map for AI that outlines the actors and practices that constitute the socio-technical practice of trustworthy AI. This map can support AI researchers and outside stakeholders in reflecting on the assumptions that underpin trustworthy AI research. It can also provide guidance for actively designing research in a conceptually and empirically grounded manner and for making informed choices about who to engage and how.

## 1 TRUSTWORTHY AI IS DEAD: LONG LIVE TRUSTWORTHY AI

Our paper proposes to approach trustworthy AI as *the socio-technical practice of actively and responsibly assessing and designing dynamic relationships of trust and control that form around AI technologies*. The paper starts from the perspective of AI researchers as central actors engaged in the assessment and design of AI. Our framework aims to support AI researchers in identifying and constructing how their practices define and establish AI trustworthiness. It can also support outside stakeholders in assessing or adopting AI research by creating greater clarity about the trust assumptions and relationships of TAI research.

Why is trustworthy AI important? “Trustworthy AI” receives much ideological, financial, political, and scientific support, but everyday users still express well-founded questions about whether to trust automated systems (Mcclain et al. 2025; Tangermann 2025). Governance and research efforts seek to make AI more trustworthy through regulation, risk management, requirements engineering, and ethics guidelines, and conferences and journals position “trustworthy AI” as its own research field (see e.g., ACM 2026; ACM Journal on Responsible Computing 2025; Fan et al. 2025). Within this emerging field, we work for an inter-institutional research institute focused on investigating and improving the trustworthiness of AI. Conversations across the institute and with others in the field suggest there is no consensus on what “trustworthy AI” means and how to assess and design AI for trustworthiness. A lack of shared understanding complicates work and collaboration in the field and communication across projects.

The complications in defining trustworthy AI stem partly from the concept itself: trustworthiness “cannot be completely guaranteed nor built entirely into an AI system” (Wirz et al. 2025, p. 9) and what trustworthiness means depends on the evaluator, context, and technology. Further, concretizing “AI” as a single category ignores the specificity of forms of data use, prediction, and agency (Suchman 2023). Instead, the term unites a plethora of ideas, practices, and technologies. Trust and trustworthiness provide a productive lens to analyze and account for the impacts of this diverse set of practices and technologies. When carefully conceptualized, this lens foregrounds socio-technical relationships of care, whether earnest or hypocritical. Moreover, trustworthiness provides a direction for navigating the ontological openness of “AI”.

AI technologies are also most *useful* when we can trust their output and delegate tasks to them without having to constantly verify. Research has shown that if AI output does not respond to users’ needs, values, and expectations, they need to expend significant effort to fine tune the technology (Alcaras & Ricci 2025). We must also be able to trust that our security and well-being is protected where AIs are employed. However, the technical workings of AI are often opaque, and their behavior is stochastic and hard to predict (Bender et al. 2021). Moreover, AI has grown into a complex infrastructure that cannot be controlled by one person or organization. Thus, jointly organizing, coordinating, and responding – activities impossible without trust – are essential to making AI work responsibly.

Trustworthiness for AI is difficult but important. This paper investigates – on a meta-level – what it means to make AI technologies more trustworthy and how this can be done. We first review what current research and governance frameworks tell us about the meaning, possibility, and problems of trustworthy AI. This review prompts us to revisit the concepts of trust and trustworthiness and discuss the difference between interpersonal and institutional trust. Our analysis allows us to expand a previous intervention to trustworthy AI (Wirz et al. 2025) and understand trustworthy AI as a socio-technical research practice that is (also) relational and interactional. To describe this socio-technical practice, we present a *trust map for AI research*, built in conversation with AI research(ers), that outlines the actors (people, things, and institutions) and the practices involved in TAI work. The map encourages reflection on important choices to make in TAI research and supports researchers in defining, assessing, and designing for AI trustworthiness.

# 2 THE CURRENT STATE OF TRUSTWORTHY AI

International governance frameworks set the tone for how trustworthy AI is commonly understood. The European Commission’s “Ethics Guidelines for Trustworthy AI” (AI HLEG 2019) states that trustworthy AI should be lawful, ethical, and robust. The framework proposes four ethical principles as the *foundation for trustworthy AI* (human autonomy, prevention of harm, fairness, and explicability) and seven key requirements for *realizing trustworthy AI* (human agency and oversight; technical robustness and safety; privacy and data governance; transparency; diversity, non-discrimination and fairness; societal and environmental well-being; and accountability). The guidelines are accompanied by an assessment list (AI HLEG 2020). Similarly, the AI Risk Management Framework (NIST 2023a), developed by the US National Institute for Standardization and Technology (NIST), states that the “characteristics of trustworthy AI systems include: valid and reliable, safe, secure and resilient, accountable and transparent, explainable and interpretable, privacy-enhanced, and fair with harmful bias managed” (NIST 2023a, p. 12). The framework suggests that the risks of AI need to be continuously *mapped*, *measured*, *managed*, and *governed*, activities for which an accompanying ‘playbook’ provides guidance (NIST 2023b). Other organizations, such as the OECD, which includes equity in AI development (Recommendation of the Council on Artificial Intelligence 2025), and the International Organisation for Standardization (ISO 2020), have also issued their own frameworks. Critics point out that these frameworks focus on the US or European context while a more global approach would require us to rethink our practical and conceptual assumptions about AI trustworthiness (Anthony et al. 2024; Wong 2023).

The EU and NIST frameworks define trustworthy AI by a set of (high level) principles to be implemented through a set of guided practices. Literature reviews indicate that these frameworks have shaped trustworthy AI research. For example, Kaur et al. (2023) use the EU’s criteria to structure a systematic review of TAI research. They emphasize the need to verify and validate if criteria have been met, balance them with accuracy, and include human oversight at all stages of the AI lifecycle. They also suggest adding *acceptance* as a criterion that requires “incorporating a mechanism to assess AI systems based on the expectations and requirements of the users” (Kaur et al. 2023, p. 7). Similarly, Kemerzell et al. builds on the EU’s criteria to create “a comprehensive catalog of quantitative metrics that practitioners can use to operationalize trustworthiness in real-world applications” (Kemmerzell et al. 2025, p. 2) and Liu et al. identify six key dimensions for trustworthy AI, borrowed from the EU guidelines, to identify work that assesses and designs AI systems for these criteria (Liu et al. 2023). Finally, Jacovi et al. suggest implementing the EU requirements as a set of contracts between technology providers and users (Jacovi et al. 2021).

Alternatively, Afroogh et al. (2024) derive a taxonomy for trustworthy AI from a review of 329 academic articles on trust in AI. They follow Dosilovic et al. (2018) in stating that for “an AI system to be perceived as trustworthy, five principles need to be fulfilled, including beneficence, non-maleficence, autonomy, justice, and explicability” (Afroogh et al. 2024, p. 7). This definition follows a standard biomedical ethics framework (Beauchamp & Childress 2026), with explicability added as an AI-specific property (Floridi & Cowls 2019). Afroogh et al. then define three parameters for trust in AI: integrity, realized through policy incentives and interventions; ability, realized through technical measures, transparency and privacy; and benevolence, realized through ethical and societal considerations such as sustainability, fairness, and social responsibility. Li et al. (2023) propose the following requirements: robustness, generalization, explainability, transparency and reproducibility (classified as technical requirements); fairness, privacy and accountability (classified as ethical requirements); and security, performance, safety, human value, autonomy, sustainability, auditability and traceability (classified as other representative requirements). They review work in the field to identify different approaches for evaluating and ensuring requirements are met throughout the AI lifecycle. Regona et al. (2026) propose six critical indicators for trust in AI, specified within a total of 18 indicators, and analyze 57 prominent publications on trust(worthiness) and AI. They suggest another five key indicators as important for trust in AI: transparency, accountability, safety, privacy and reliability. Finally, Glikson and Woolley (2020) review empirical research from the field of human-computer interaction to identify what helps people trust AI systems in practice. They identify not only transparency and reliability but also factors such as tangibility, task characteristics, and immediacy behavior. Rather than capturing properties and governance mechanisms for AI systems, these indicators describe the quality of the interaction between users and technologies. The authors also highlight the role that emotions and relatability play in facilitating trust.

Taken together, research under the umbrella of “trustworthy AI” (TAI) can follow two lines of investigation often discussed together: 1. Assessing and ensuring the “trustworthiness” of AI technologies through system properties, behaviors, and governance mechanisms and/or 2. Investigating factors that lead people to “trust” AI technologies. Work on *trustworthiness for* AI focuses on the design, evaluation, and governance of AI technologies while work on *trust in* AI studies the attitudes and behaviors people take towards these technologies. The chosen line of investigation shapes how a TAI effort is framed: Kaur et al. describe the *objective of trustworthy AI* work as preventing undesirable behaviors of AI systems so that they “behave as intended without causing harm to the users or society, thus leading to trust in the systems” (Kaur et al. 2023, p. 3). In contrast, work on *trust in AI* focuses on “the willingness of people to accept AI and believe in the suggestions, decisions made by the system, share tasks, contribute information, and provide support to such technology” ((Siau & Wang 2018) cited by (Afroogh et al. 2024, p. 2)). Trust in AI is more positively oriented at identifying actors that lead people to accept, adopt, and use AI. The notion of “trust calibration” bridges the two, identifying what people need to know about AI technologies to make informed trust decisions (see e.g., Schlicker & Langer 2021; Wischnewski et al. 2023; Zhang et al. 2020).

# 3 THE PROBLEMS WITH TRUSTWORTHY AI

Our review illustrates the lack of conceptual or methodological unity in the field of trustworthy AI, with criteria covering a wide range of societal and technical aspects. It is often not clear how principles and criteria relate to trust and trustworthiness, a criticism Margit Sutrop’s (2019) already posed to the EU’s framework. “Ethical” and “trustworthy” are often used interchangeably; for example, Jobin, Ienca, and Vayena’s (2019) work on values in AI ethics guidelines is often cited in discussions on trustworthy AI (e.g., Afroogh et al. 2024; Broniatowski et al. 2026; Kaur et al. 2023). Moreover, the field faces the criticism that its basic concept is a misnomer because AI technologies cannot meaningfully be trusted or described as trustworthy (see e.g., Freiman 2023; Nickel et al. 2010; Ryan 2020). Critics argue trust is more than reliance and trustworthiness is more than reliability (see e.g., Durán & Pozzi 2025); being trustworthy, in this account, involves mental states and moral attitudes such as benevolence, empathy, and goodwill that cannot be ascribed to machines (Nickel et al. 2010; Ryan 2020). While AI systems may be designed to perform tasks predictably and function reliably, they do not possess the mental states and moral attitudes needed to be trustworthy. Instead, Rieder et al. argue, we can only meaningfully trust the people and social systems behind AI (Rieder et al. 2021). AI systems may be said to be trustworthy only indirectly when they are designed and overseen by accountable people and institutions.

However, empirical studies suggest that people interact with (AI) technologies in ways that resemble trust. A recent study queried Prolific workers and found that people comfortably assign notions of trust and trustworthiness to AI, despite finding them less meaningful than when assigned to humans (Landes et al. 2026). As Lewis and Marsh point out, discussions on whether trust in AI makes sense “somewhat miss the point, which is that people are going ahead and basically doing their own thing anyway [i.e., trust technologies], and that we should probably help them” (Lewis & Marsh 2022, p. 33). Broader notions of trust may then encompass interactions with AI technologies where people take a leap of faith (Braun et al. 2021). Coeckelbergh (2012) argues that trust emerges from social relations: when AI technologies are integrated into social relations, they become part of their trust fabric. Consequently, people trust AI technologies as *quasi-others* (Bareis 2024; Coeckelbergh 2012). Thus, *people take on trusting attitudes and behaviors towards AI* while it remains debatable *whether AI can take on the emotional and moral task of being trusted*.

To conclude, our review shows: 1. we need a flexible but shared approach to making AI more trustworthy; 2. this approach must be conceptually grounded in trust and trustworthiness; 3. it must accommodate the moral and emotional dimensions of trust while acknowledging that people can develop trust relationships with AI.

# 4 TRUST

To develop a grounded understanding of trust and trustworthiness, we turn to philosophy and the social sciences. Trust can be described as an attitude, a behavior, and a relationship (see e.g., John & See 2004). Karen Jones (1996) describes trust as an “attitude of optimism” that those who trust (the *trustor*) take towards those they trust (the *trustee*). Those who trust believe in the goodwill of those they trust, and that the other will be competent to do what they are being trusted with and act in their best interest. In a state of trust, we interpret information from and about the trustee favorably (Jones 1996, p. 12). Likewise, in a state of *distrust*, we adopt an attitude of *suspicion* towards the other and question the validity of information we receive (Jones 1996, p. 7). When we distrust, we believe someone is *actively disappointing* our trust (Hawley 2014).

An attitude of trust leads us to *trusting behavior* where we allow the trusted party to exercise control over something that is valuable to us and let them “dangerously near the things [we] care about” (Jones 1996, p. 4). We make ourselves *vulnerable* to their actions and surrender power and agency to them without being able to control their subsequent actions (Baier 1986). A prominent definition describes trust as “the willingness of a party to be vulnerable to the actions of another party based on the expectation that the other will perform a particular action important to the trustor, irrespective of the ability to monitor or control that other party” (Mayer et al. 1995, p. 712). The willingness to take a *risk* is central to trust (Mayer et al. 1995; Rousseau et al. 1998; Wirz et al. 2025). Different people may have different propensities to trust, depending on their personality, level of risk adversity, or even age (Hoff & Bashir 2015; McKnight & Chervany 2000; Sztompka 1997). At the same time, trust can also be *learned* through experiences (Hoff & Bashir 2015).

Making the decision to trust creates a *trust relationship* between two (or more) parties (Jacobs 2021). This relationship is characterized by an *object of trust*: Meaningful trust is bound in scope, and we would be wary of absolute or blind trust (Nooteboom 2007, p. 38). As a tripartite relationship, trust includes a trusting party, a trusted party, and something (or someone) they are being trusted with (see e.g., Jacobs 2021, p. 576). This relationship creates or solidifies a power imbalance where the trusted party can exercise *discretionary power* over the trusting party in ways that can affect them both benevolently and adversely (Baier 1986, pp. 237–240). This power imbalance can materialize as an *information asymmetry* (Botsman 2017, pp. 27–28, based on Arrow 1963), where the trusting party has less information, and consequently less power to control a process or make an informed decision, than the trusted party. Information flows play a central role in trust relationships (O’Neill 2020). It is the absence of full information or our inability to comprehensively interpret information (e.g., in the case of medical decision-making, see (Nickel & Frank 2020)) that create the need for trust. Transparency and accountability support the trustor in assessing trustworthiness, but the *absence* of at least some transparency characterizes active trust. The power imbalance inherent to a trust relationship creates *vulnerability* for the trusting party, mitigated by *appropriately* placed trust, and the trusted party’s trustworthiness. The emerging power imbalance does not lead to domination because the trustee is willing and able to act in the trustor’s best interest and consequently does so.

Trust thus comes with significant risks but also bears important opportunities. It is a necessary component of our social and professional lives (see e.g., Simon 2020) and essential to our success and ability to act in the world (Sztompka 1997, p. 7). Most things in life we cannot achieve on our own and we often cannot take care of what truly matters to us singlehandedly (Baier 1986, p. 238). The need for trust arises whenever we are pursuing goals or collaborating with others (Baier 1986; Mayer et al. 1995). Moreover, as Niklas Luhmann has suggested, trust reduces complexity in our lives and allows us to efficiently process information and make decisions (Luhmann 1973/1979). Because trust removes the necessity to control and verify, which is time and resource intensive, it allows for more complex social relations.

# 5 TRUSTWORTHINESS

Trustworthiness is the basis for appropriate trust, and refers to a potential trustee’s attributes, characteristics, behaviors, and skills that give a trustor reason to trust them. Assessing trustworthiness requires analyzing information important for deciding whether to trust someone (O’Neill 2020); how much and which kind of information to provide to users is a fundamental challenge for trustworthy AI (Pieters 2011). Trustworthiness can be grounded in rational, emotional, and/or moral considerations. Rational considerations pertain to the competence and predictability dimensions of trustworthiness. These dimensions refer to whether the trustee can do what they are being trusted with and can be depended upon to do so consistently (Botsman 2017, pp. 125–126; Lewis & Marsh 2022, p. 38). Mayer et al. describe these dimensions as the “ability” dimension of trustworthiness (Mayer et al. 1995, p. 717). Competence, reliability, and ability are described as rational considerations because they refer to an evaluation of the trustee’s (technical) skills and capacities. In the case of AI, this could mean assessing whether a system can reliably fulfill a certain task. Rational choice accounts of trust focus on competence and predictability and conceptualize trustworthiness as *reliability* (Nickel et al. 2010; Ryan 2020, p. 4).

More comprehensive accounts of trust however argue that trust is *moral* and *emotional* and that trustworthiness includes normative and affective considerations (Baier 1986; Durán & Pozzi 2025; Nickel et al. 2010; Ryan 2020), captured by the *integrity* and *benevolence* dimensions of trustworthiness (Botsman 2017, p. 126; Lewis & Marsh 2022; Mayer et al. 1995). Integrity speaks to the trustee’s commitment to fulfilling the expectations placed on them. It means the trustee communicates honestly about their abilities and intentions and is committed to certain values and responsibilities. The trustor’s belief in the trustee’s integrity implies that they believe the trustee adheres “to a set of principles that the trustor finds acceptable” (Mayer et al. 1995, p. 719). Benevolence refers to an alignment between the trustee’s and the trustor’s intentions: whether the trustee has the trustor’s best interest at heart, whether they are committed to safeguarding the trustor’s well-being, and whether they *empathize* and care about the trustor’s needs (Nooteboom 2007, p. 41). Jones describes *rich trustworthiness* (Jones 2012, p. 74) as being trustworthy in a moral sense: being honest about the limits of one’s competence and reliability and providing the trustor with accurate information to appropriately scope their trust.

In what Anette Baier calls a “moral” trust relationship (Baier 1986, p. 232), or what we may understand as a *reciprocal* trust relationship, the trusted party takes on *responsibility* for fulfilling the expectations placed on them and a *fiduciary* role for another’s interests and well-being. The trusted party proves themselves trustworthy for the trustor. A moral trust relationship thus also comes with vulnerability for the trustee: To fulfill the expectations placed on them, they must be able and prepared to take responsibility and the risk of failing. Jones points out that unwelcome trust may even feel coercive because it places responsibilities on someone that they may not be prepared or able to take on (Jones 1996, p. 9). But being trustworthy also comes with advantages: As Nooteboom (2007) observes, it creates *social capital* that unlocks societal, professional, and financial opportunities. At the same time, a trustworthy party needs to be able to withstand corrupting forces like conflicts of interests or external pressures (Jones 2012; Nooteboom 2007).

While an expectation of competence and reliability can be disappointed in a technical sense, trust can also be *betrayed in a moral and emotional sense* (Hawley 2014). This happens when a trusted party intentionally or neglectfully acts against the trusting party’s best interest or violates the relationship’s commitments. But trust also makes us more willing to forgive a mistake because we believe in the trustee’s moral commitment to our wellbeing and their good intentions (Baier 1986, p. 238). *Warranted trust* is placed when a party adequately assesses another party’s trustworthiness (McLeod 2023). Six et al. show that people rely on signals that others send to assess their intentions in the relationship (Six et al. 2010). They suggest that to be perceived as trustworthy, the trustee needs to demonstrate that they are in an altruistic “solidarity” frame of mind, rather than in a hedonistic or opportunistic frame focused on the pursuit of self-interest. This shows the other that they “will be directly and favorably moved by the thought that someone is counting on her” (Jones 1996, p. 8). “[R]elationship signalling” actions can convince a potential trustor of the potential trustee’s commitment to the trust relationship (Six et al. 2010).

A gap between someone’s *perception* of someone else’s trustworthiness and their *actual* trustworthiness can lead to unwarranted trust. A trustee may use the trust placed in them to pursue their goals without safeguarding the trustor’s interest and well-being. Baier highlights that “[e]xploitation and conspiracy, as much as justice and fellowship, thrive better in an atmosphere of trust. There are immoral as well as moral trust relationships, and trust-busting can be a morally proper goal” (Baier 1986, pp. 231–232). In the case of AI, researchers and experts who assess and design for the trustworthiness of AI systems take on a *fiduciary* responsibility to support others in adequately calibrating their trust in AI systems. *AI literacy* can *empower* people to make well-informed judgments about the trustworthiness of AI systems and even support ‘trust-busting’ for AI.

## 6 FACILITATING APPROPRIATE TRUST IN AI

Our outline of trust and trustworthiness allows us to conceptually ground our approach to trustworthy AI. At the same time, this approach needs to be *politically and socially accountable*. As Freiman (2023) points out, erroneously attributing trustworthiness to AI systems is not just a conceptual mistake but may prevent responsibility, accountability, and liability. Durán and Pozzi argue that labeling AI as trustworthy may lead AI developers and designers to outsource their responsibility to AI systems (Durán & Pozzi 2025, p. 16). Likewise, Stamboliev and Christiaens (2024) caution that corporations can capture the label to advance economic interests that clash with ethical requirements under the guise of stakeholder agreement. And Laux (2024) even proposes that we need institutionalized *distrust* in AI *and* its human oversight to ensure democratic accountability for AI systems. Without accountability, labeling AI technologies as “trustworthy” may lead to “trust-washing” as a form of “ethics-washing” (see e.g., Bietti 2020; Wagner 2018). Ethics-washing warns that certain actors, particularly corporations, may claim to engage in ethical conduct to benefit their reputation and avoid regulation without actually engaging in meaningfully ethical practice. A member of the EU’s high-level expert group that wrote its TAI guidelines, for example, voiced this critique out of frustration over the ways in which industry lobbying watered down ethical imperatives within the commission (Metzinger 2019).

Unjustly labeling an AI system as trustworthy can get people to *misplace* trust – and hence to buy – into AI systems that fail to safeguard their interests and well-being. ‘Warranted trust’ or ‘trust calibration’ are technical approaches to mitigate such *over-trust* in AI (e.g., Schlicker & Langer 2021; Wischnewski et al. 2023). They built on the idea of placing *appropriate* trust in AI systems, based on their actual behaviors and capacities (see e.g., Schlicker & Langer 2021; Wischnewski et al. 2023; Zhang et al. 2020). Trust in AI is well calibrated when someone’s *perceived* trustworthiness equals the system’s *actual* trustworthiness. As Tomsett et al. put it (2020 p. 3), “[t]rust [in AI] is well calibrated when the human sets their trust level appropriately to the AI’s capabilities, accepting the output of a competent system but employing other resources or their own expertise to compensate for AI errors.” Good trust calibration requires the ability to assess a system’s trustworthiness with regards to certain tasks and contexts. If we focus on the ability and reliability dimensions of trustworthiness, trust calibration will mainly depend on an assessment of the system’s capacities and functionalities. This assessment requires appropriate skills, expertise, and resources, and a very narrowly scoped use case scenario. But if we do not have the ability to fully audit the system and anticipate all scenarios, we need to place more importance on the normative and affective dimensions of trustworthiness. In this case, warranted trust will depend on our accurate assessment of the values and commitments of those who evaluate, build, operate, and govern AI *for us*. Lee and Moray’s (1992) early work already recognized that knowing the purpose with which a system was built contributes to trust in the system. Different kinds of experts and institutions, including AI researchers, can act as *trust facilitators* to support others in appropriately calibrating their trust in AI and make AI systems more *accountable*.

## 7 INTERPERSONAL AND INSTITUTIONAL TRUST

Previously, we conceptualized trust as a tripartite relationship between two parties. However, in real life, we commonly operate within more complex, intertwined relationships of trust and control that include multiple actors, referent objects, and institutions. Many of our real-life trust relationships are embedded in *chains and webs of trust*. We often rely on trust facilitators to mediate and calibrate our trust in someone or something. Institutional requirements and control mechanisms as well as social norms and shared values can also facilitate trust in others. We may trust someone because someone else vouched for them or because we trust the institutions that regulate their behavior. Rachel Botsman for example points to the role of rating and scoring systems for creating trust in services, ride shares, and the like (Botsman 2017). Previous literature has differentiated between *interpersonal* and *institution-based* trust. *Interpersonal trust* refers to trust relationships that build on personal interactions and experiences or on social relations, such as someone’s reputation within a community (Rousseau et al. 1998; Shapiro 1987). However, in large-scale societies it is not always possible to build on personal experience or relationships when the need for trust arises. Instead, trust in others may be institutionally mediated, for example when institutional mechanisms such as laws and certification systems seek to ensure that someone acts in a trustworthy manner (see e.g., Cook & Santana 2020, pp.197-199).

Shapiro describes these mechanisms as *social-control strategies*, arrangements of verification and control that prevent trusted but personally unfamiliar actors, such as doctors, bankers, or journalists from abusing trust (Shapiro 1987). Professional norms and standards guide these actors’ behavior to increase their trustworthiness. *Impersonal trust* “arises when social-control measures derived from social ties and direct contact between principal and agent are unavailable, when faceless and readily interchangeable individual or organizational agents exercise considerable delegated power and privilege on behalf of principals [i.e., trustors] who can neither specify, scrutinize, evaluate, nor constrain their performance” (Shapiro 1987, p. 635). Security scholar Bruce Schneier speaks of *social trust* to describe our ability to trust others because we trust in the laws and security technologies that govern them (Schneier 2025). We may be able to trust others when we believe institutions regulate their behavior to protect our interests and well-being. For institution-based trust, we need *institutional trust*: trust in the institutional[1] structures that govern behaviors and create shared values and expectations (Nooteboom 2007, p. 30). As McKnight and Chervany describe, “[i]nstitution-based [t]rust means one believes the needed conditions are in place to enable one to anticipate a successful outcome in an endeavor or aspect of one’s life” (McKnight & Chervany 2000, p. 830). Sztompka however observes that the *democratic* social and political order institutionalizes *distrust* through principles such as civil and personal rights, separation of powers, rule of law, and free elections (Sztompka 1997). Interestingly, this institutionalization of distrust is what enables a culture of trust, both with regards to other individuals and institutions.

So, while we may not be able to ascribe moral and emotional commitments to AI technologies, we can ascribe them to the institutional and social systems that govern them, and to their members, who may embed values through approaches like value-sensitive design (Friedman & Hendy 2019). Thus, oversight mechanisms for AI, which many TAI definitions and guidelines include, can create norms and institutions that control AI systems and ensure people can accurately calibrate their trust in these systems. In this case, trust in AI is *inferred* (Everett et al. 2026) and based on trust in the people and systems behind it (Rieder et al. 2021). To what extent such trust is currently warranted is a different question. Industry trends towards increasing user engagement at the cost of user safety for example have demonstrated that AI technologies often function in ways detrimental to users’ interests and well-being (Domínguez Hernández 2023; Jamali 2025).

In this atmosphere, researchers take up an important, even vital, role in supporting *appropriate and moral* trust relationships around AI, mediated by institutional control mechanisms. Given their technological expertise *and* commitment to the public interest, academic AI researchers are uniquely situated to interrogate the trust relationships that form around AI technologies and identify ways to meaningfully increase AI trustworthiness. Professional norms, such as scientific values and methodologies, and institutional norms, such as transparency and peer review, support them in doing so. Consequently, AI researchers take up an important role in assessing, facilitating, and communicating about the trustworthiness of AI systems. This responsibility creates the difficult but important question of how to know what makes AI trustworthy and how to properly account for the value of trustworthiness in AI research.

[1] Bart Nooteboom defines institutions “as rules or habits that condition, i.e. enable and constrain, action, apply universally to a group of people, have normative content or import, and carry sanctions for non-compliance, including non-material sanctions such as loss of legitimacy” (Nooteboom 2007, p. 32).

# 8 A NEW APPROACH TO TRUSTWORTHY AI

We have seen that defining “trustworthy AI” or attaching a label of “trustworthiness” to AI is, in some sense, impossible. Regardless, trustworthy AI is something that is happening in the world, that people want to do, and that is even normatively desirable if done properly. What, then, are researchers (and others) doing when assessing and designing for the trustworthiness of AI systems? When we analyze AI through the lens of trust/trustworthiness, we search for the places where people can voluntarily surrender agency to an AI technology because they hold the justified belief that their interests are regarded and their well-being is protected. When making AI technologies more trustworthy, we need to mitigate the vulnerabilities that emerge in the context of AI through relations and actions of *care*. The desire to be trustworthy, and protect others from untrustworthy technologies, speaks to a fundamental recognition of our human interdependencies and our wish to respond to this interdependency in solidarity (Jones 1996, 2012). Analyzing unjust inequalities and acts of domination shows us where *not* to use AI technologies or even resist them. Finding out when we *can* trust AI shows us how to use such technologies responsibly and finding out when *not* to trust them shows us where to install control and oversight. If we approach AI as a complex socio-technical infrastructure and its associated practices, governed by social interactions and institutional relations, we can understand *trustworthy* AI as a specific way of organizing this infrastructure. In this sense, we can conceptualize trustworthy AI as the socio-technical practice of responsibly accounting for and mitigating the vulnerabilities that AI technologies create for those who use them in a trusting manner. Consequently, we propose to approach trustworthy AI as *the socio-technical practice of actively and responsibly assessing and designing dynamic relationships of trust and control that form around AI technologies*. With this approach, we follow Gille and Ienca (2020 p. 1) who conclude that “any debate on trust and AI should focus on the entire relationship-building process and not on the trait of trustworthiness alone,” which seems warranted given that “trust and trustworthiness are relational concepts” (Wirz et al. 2025, p. 2). Our approach supports the trustworthy development and employment of AI technologies by demonstrating how shared values are accounted for and how different people’s and groups’ interests and well-being are protected. This approach avoids defining trustworthy AI via a list of (not necessarily coherent) attributes and it accommodates the (disciplinary) variety of work in the field that includes the *evaluation*, *design,* and *governance* of AI. The term *socio-technical* highlights that trustworthy AI needs to account for the interplay of technological, human, and environmental/organizational factors and that its primary concern is AI’s impact on *people* (Baxter & Sommerville 2011; Mumford 2006). This approach thus answers to Chung et al.’s observation that “a sociotechnical framework—combining functional reliability with social value alignment—is necessary” for grounding trust in AI (Chung et al. 2026, p. 2).

Wirz et al. (2025) have already highlighted the perceptual character of AI trustworthiness. They argue that whether and why AI is trustworthy depends on an audience’s perception and the question’s context. We add that trustworthiness is not only perceived in context but also *created* through actions and constituted in interactions. When AI researchers evaluate or improve the trustworthiness of AI systems, they do this *for someone* and in a *specific context* – they *facilitate* an audience’s (appropriate) trust in AI. The outcome of this effort depends on the researchers’ relationship to this audience, shaped by their mode of engagement and communication *and* their institutional environment. Consequently, we extend Wirz et al.’s intervention and suggest that AI trustworthiness is not only *contextual* and *perceived* but also *relational* and *interactional*:

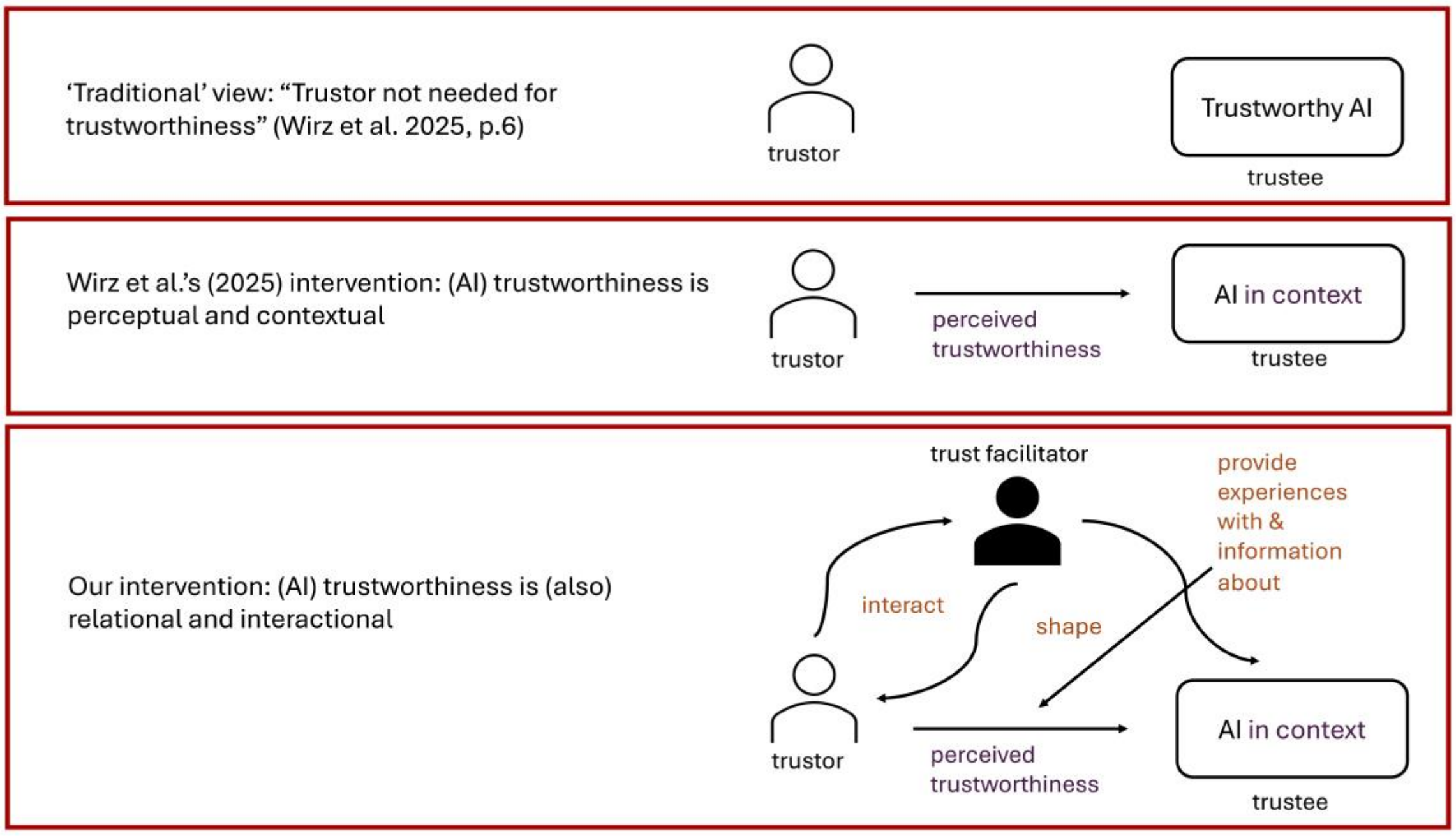

Figure 1 TAI is contextual, perceptual & relational, interactional

# 9 MAPPING TRUST ACTORS AND TRUST PRACTICES IN AI RESEARCH

Interpreting TAI as contextual, perceptual, relational, and interactional poses the questions of who TAI researchers engage in their work and how they relate and interact with them. How do AI researchers acquire knowledge about the perceptual and contextual factors of AI trustworthiness? And how do they facilitate an appropriate understanding of AI trustworthiness for others? To answer this, our paper conceptualizes a *trust map for AI research* (Figure 2). This map illustrates the actors and practices that the enterprise of trustworthy AI commonly involves. Together, actors and practices constitute the *trust relationships* that trustworthy AI efforts (seek to) create or assess.

Our map is based on our review of existing approaches to trustworthy AI and of conceptual and sociological work on trust and trustworthiness, and on our own experiences as social science researchers working alongside multidisciplinary AI researchers. Iterative conversations with a diverse set of AI researchers from computer science, human computer interaction, and public policy also informed the map. These researchers led diverse projects affiliated with the same research institute the authors work for. The researchers are employed across four different academic institutions, and their work focuses on different societal and technical approaches to AI development and governance. However, their research projects had two criteria in common: a focus on the *value* of trust and a commitment to the *practice* of engaging feedback from potential trustors. When presenting our map, we cite publications from these projects.

We hope our map will support AI researchers in conceptualizing their approach to trustworthy AI and communicating about the possibilities and limitations of their work. We wish to create a shared vocabulary that is conceptually rooted and allows a sometimes disjointed and always multidisciplinary research community to engage with one another and the public. The map visualizes the trust relationships that emerge in the context of TAI efforts and the practices that build them. This visualization allows TAI researchers to reflect on how they envision their audience and the context in which this audience relates to AI, how they decide on how to engage this audience, and how they define AI trustworthiness. Many projects are already explicit about these factors, but others operate on more *implicit assumptions*. Researchers derive such assumptions from, for example, their belief in shared norms, such as democratic values, from processes of identification, such as their own experiences and challenges, and from empathic practices of seeking to put themselves in others’ shoes.

The illustration below provides an overview of our trust map. In the next section, we describe the different trust actors that are part of this map (people, institutions, and things) and the kinds of practices they engage in.

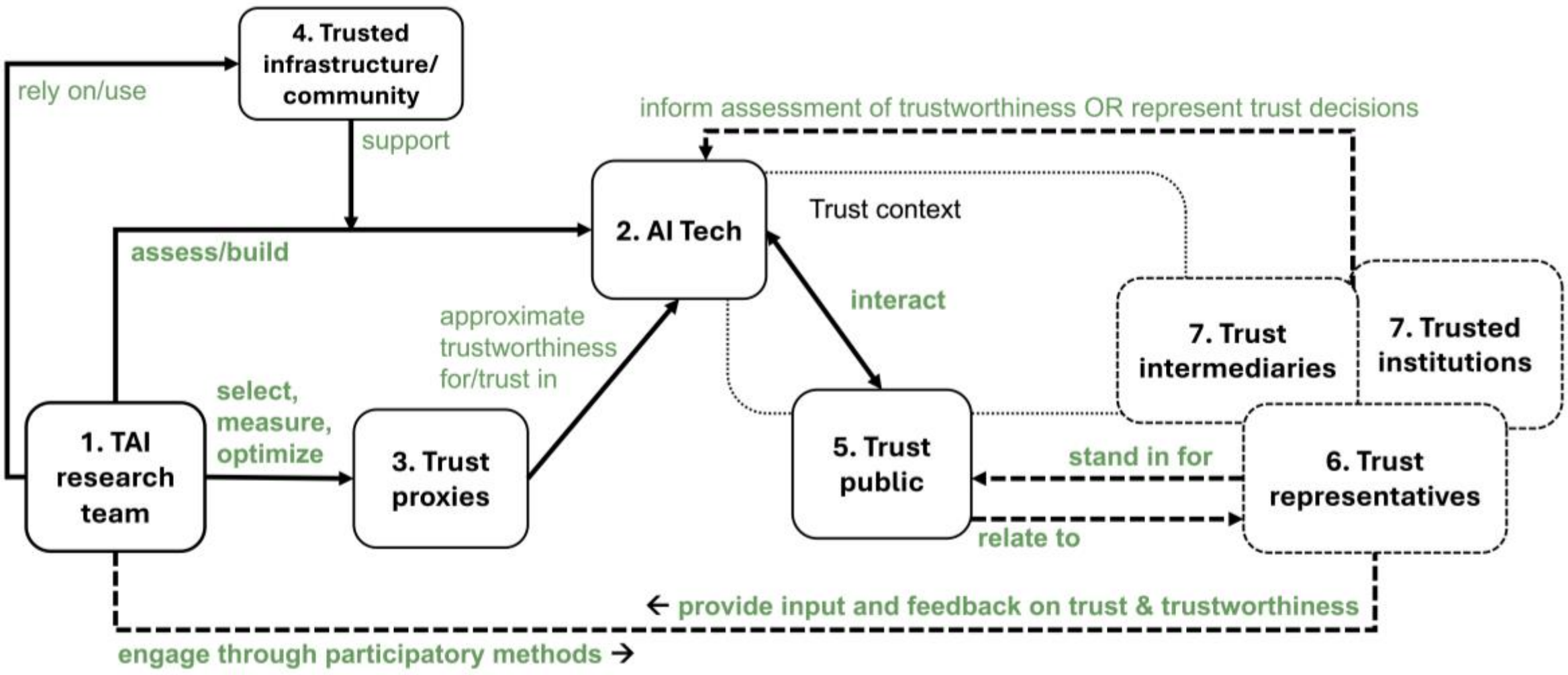

Figure 2 A Trust Map for AI Research

## 9.1 TAI Research Team

The TAI research team – the group of people engaged in a trustworthy AI project – is the first actor on our map. We conceptualized the map from this team’s perspective; a trust map for AI might look different when drawn from an industrial production or user perspective. This perspective also makes our own trust relations transparent: we drew the map with an attitude of trust towards TAI researchers. A TAI team’s institutional environment shapes its approach to AI trustworthiness. TAI research teams may be situated in (collaborations of) public and private universities, non-governmental and governmental institutions, surveillance agencies, private corporations, or others. This institutional situatedness, and the conditions and incentives perceived to govern it, also shapes others’ trust in the work; clarifying a team’s situatedness accounts for institutional and institution-based trust.

A team’s disciplinary constitution also shapes its approach: as McKnight and Chervany point out, “a disciplinary lens causes psychologists to see trust as a personal trait, sociologists to see trust as a social structure, and economists to see trust as an economic choice mechanism” (McKnight & Chervany 2000, p. 827). Broniatowski et al. observe that a person’s or community’s worldview may also shape how they approach trustworthy AI (Broniatowski et al. 2026). The TAI team’s perspective shapes how it investigates an AI system’s trustworthiness, which stakeholders it engages with, and which methods it uses. In our conversations, technical AI researchers focused particularly on assessing and developing statistically measurable properties or behaviors for systems (e.g., Moayeri et al. 2025; Nguyen et al. 2025), while HCI researchers focused on the ways people interacted with AI systems (e.g., Xiao et al. 2025), and governance researchers focused on how AI policies were written and developed (e.g., Aaronson & Moreno 2025). Interestingly, this distinction mirrors Wirz et al.’s distinction between the development, use, and governance context of an AI system.

## 9.2 AI Tech & Trust Context

Another important actor of our trust map is the AI system or application at hand. To understand what AI trustworthiness means or how to approach it, the reference object needs to be clearly defined and described. This clarification shapes the identification of the trust map’s other components. “AI” might be defined with varying levels of granularity. Projects that work on improving the technical specificities of a system, such as a self-driving car algorithm, may have a narrower definition of AI tailored to one domain or purpose. Others that focus on broader topics like AI governance might capture a bigger range of information technologies or discursively define “AI”. In their research on whether governments engage public participation when writing AI policies, Aaronson and Moreno (2025) for example did not define the term but looked at policy initiatives that referred to it. In clarifying what is meant by “AI” in any given context, we can “demystify” the term as magic (Baas & Van Voorst 2026) and avoid trust-washing. When defining “AI”, it is important to articulate the *trust context* for which the technology’s trustworthiness, or trust in it, is assessed and designed. This context describes how the technology is used and in which environment or societal structure it operates and interacts with. How a team envisions the role of AI in context shapes who it sees as potential trust publics, the kinds of risks it seeks to mitigate, and how it does so.

Spelling out potentially implicit assumptions about their AI system help researchers refine their approach to AI trustworthiness. For example, a project that analyzed generative AI’s infringements on an artist’s unique style (Moayeri et al. 2025) narrowed down the trust context to image generation and copyright infringements and developed a tool to assess AI outputs within this scope. This demonstrates that defining “AI” and its trust context is important for scoping AI trustworthiness.

## 9.3 Trust Proxy(ies)

Because trust and trustworthiness are abstract constructs that can be challenging to measure directly (Everett et al. 2026; A. Z. Jacobs & Wallach 2021), TAI researchers must define *trust proxies* to approximate and assess *trust in* or *trustworthiness of* AI systems. Trust proxies are the criteria, parameters, and/or variables used to assess and improve an AI technology’s trustworthiness or indicate people’s trust in it. TAI projects may measure trust proxies to describe trust in or trustworthiness of AI technology, or they may seek to optimize proxies to improve trust calibration or the trustworthiness of AI systems. How trust proxies are defined and measured shapes how AI trustworthiness is constituted because measurements *create* data and bring categories into existence (Pine & Liboiron 2015). One common trust proxy may be self-reported trust: asking people whether they trust an AI system. However, such reporting may not correlate with actual trusting behaviors (Everett et al. 2026, pp. 7–8). Another trust proxy may be *acceptance*, measuring whether people *use* a system. However, TAI research on people’s use of machine translations, for example, found that people often relied on such translations even when they did not have a lot of confidence in their outputs because they had no other available options (Xiao et al. 2025). Consequently, other TAI projects may measure a system’s behavior independently of user decisions or attitudes. A project that sought to make a self-driving car algorithm safer for potential passengers for example used statistically predictable collision rates, measured within a simulation environment, as its trust proxy (Tabrizian et al. 2024, 2026). Consequently, identifying proxies for evaluating and measuring trust in and trustworthiness of AI can be challenging and heavily context dependent.

Defining clear trust proxies, and reflecting on our choices, again helps researchers to *scope* AI trustworthiness. How a research team approaches trustworthy AI shapes its definition, measurement, and optimization of trust proxies because trust proxies translate broader societal or ethical aspects of trust and trustworthiness to technological criteria, variables, and algorithms. For example, in the copyright project mentioned above, the legal standard of *substantial similarity* that indicates a potential copyright infringement was translated to a technical classification problem for an LLM (Moayeri et al. 2025). Likewise, a project on algorithmic fairness translated a human experiential intuition of what constitutes fair judgment to a mathematical formula that can be tested and algorithmically implemented (Nguyen et al. 2025). The latter project assumed that improving technical fairness in ways that resonate with people’s perception of fairness as a societal value would make AI systems more trustworthy. To test and validate trust proxies, TAI researchers also translate technical proxies back to the societal and human level: Both the copyright and the fairness project evaluated the validity of their technical measures against the human judgement of Prolific workers.

## 9.4 Trusted Infrastructure & Community

In their work on assessing and designing AI technologies with the help of trust proxies, AI researchers themselves need to do a lot of trusting. AI research projects commonly build on a trusted infrastructure and community that influences how they approach AI trustworthiness. To understand a TAI project, we need to pay attention to the trusted infrastructures and communities that shape it.

For one, TAI researchers build on previous work from the scientific or engineering research communities. They draw from the results of previous projects, whose accuracy and truthfulness they cannot verify in detail. Consequently, researchers must trust the institutions and norms that govern the integrity of scientific work. For example, Aaronson and Moreno built on the OECD’s previous insights when proposing that public participation in AI governance will build trust in AI (Aaronson & Moreno 2025). Likewise, some TAI projects specifically focus on *providing* trustworthy AI infrastructure that others without substantial technical knowledge and know-how, such as social science researchers and educators, can use (see e.g., Teach Anything 2026).

Moreover, AI is usually not built from scratch but developed on top of an assemblage of existing technologies, datasets, techniques, and a complex infrastructure. TAI teams must trust that the data and model components they rely upon work as intended and fulfill certain functions and criteria. After all, the trustworthiness of their own project partially depends on the trustworthiness of the infrastructural components they use. In practice, this means AI researchers must make difficult decisions about which infrastructural components and communities to trust. Their assessment may be based on technical criteria that refer to competence and reliability, but may likewise involve questions of benevolence and integrity, such as when they trust the scientific ecosystem behind preexisting research or the work of esteemed colleagues. As one example, the TAI team working on copyright detection built, trained, and evaluated its tool based on the WikiArts database, a community-governed public artwork database. By doing so, they only used images governed by fair use and available in the public domain (Moayeri et al. 2025, p. 5). Likewise, the algorithmic fairness team tested its approach on existing datasets that contained data on criminal history, demographic features, and household income and that were curated and published by legal and governmental institutions (Nguyen et al. 2025, p. 1878). Finally, the self-driving car project ran its simulations within an open-source simulation environment initially developed at the German Aerospace Center (German Aerospace Center (DLR) n.d.; Tabrizian et al. 2024, p. 3; 2026, p. 35568).

## 9.5 Trust Public(s)

When TAI researchers seek to make AI more trustworthy, they do this *for* someone. As we have illustrated, trustworthiness describes good reasons someone has for trusting someone else. Consequently, a TAI team needs to explain who their *trust public* is – so who the target audience of their TAI effort is – and how they envision this public. Though it is possible to define shared criteria for trustworthiness or make convincing arguments for what should count as such, these criteria will only be meaningful in relation to a specific audience. AI is not just trustworthy, but it is, if at all, trustworthy *to* someone, and different people or groups may have different perceptions of a system’s trustworthiness (Wirz et al. 2025). Such differences depend on people’s previous experiences with the institutions involved, on the vulnerabilities they feel exposed to or the risks they must take, and on their previous experiences with similar systems. Research has for example shown that AI technologies display different levels of accuracy, usefulness, and inclusiveness depending on factors such as language, culture, or (dis)ability (e.g., Ananthram et al. 2025; Buolamwini & Gebru 2018; Kameswaran et al. 2026; Pava et al. 2025; Zhou et al. 2025). Dispositional, situational, and learned factors shape how people *perceive* the trustworthiness of AI systems *and* the criteria which make them trustworthy. Historical relations of trust and distrust might propagate to how a trust public assesses the trustworthiness of an AI project.

Defining the trust public allows the team to scope AI trustworthiness, reflect on their choice of trust proxies, and identify the best way to engage this public and protect its interests and well-being. Trust publics can be implicitly assumed or explicitly addressed and narrowly defined or they can be broad and vague. For example, the AI fairness project discussed above focused on a general public, taken to value fairness in legal and financial decision-making (Nguyen et al. 2025). Other projects may be more precise: the copyright project (Moayeri et al. 2025) for example focused on artists who want to enforce copyright claims against AI and on legal decisionmakers seeking to make appropriate legal judgements. Defining trust publics makes explicit previously implicit factors, such as the fact that both projects predominantly apply to trust in an American context. In any case, the more clearly a trust public can be identified, the more precisely trustworthiness can be defined, operationalized, and scoped. When defining trustworthiness, TAI researchers must account for how the trust public interacts with the AI system. Such trust publics do not always have to be the users of a technology – they may also be those governed by a technology or impacted by *others’* use. People may for example trust an AI system because they believe safeguards have been put into place to protect them from others’ (ab)use of this system. Thus, how a trust public interacts with AI in context shapes the vulnerabilities and risks to account for in a TAI effort.

## 9.6 Trust Representatives

Once a trust public has been identified, the TAI team must *access* this public’s reality to learn about their expectations and what would make the system trustworthy *to them*. They must search for ways to relate to this public, identify their interests, and safeguard their well-being. They must also interact with this public to build a trust relationship and communicate scientific insights. However, trust publics may be broad groups of people who share certain commonalities, but who cannot all be engaged. Consequently, TAI researchers might rely on processes of identification, empathic reasoning, and representation to access and interact with the trust public. They may identify themselves with the trust public and hypothesize about the system’s trustworthiness based on their own experiences. They may also reason about use case scenarios and interactions between trust publics and AI systems. Alternatively, the research teams might also more directly engage *trust representatives*: people or groups chosen to represent a broader public and provide input on their behalf. For example, the fairness project tested whether people would consider effort-aware algorithmic decision-making as fairer than conventional decision-making by engaging feedback from Prolific workers. They constrained participation in the study by requiring a “Bachelor’s degree, U.S. residency, and English fluency” (Nguyen et al. 2025, p. 1880), indicating how they imagined the trust public. The machine translation project recruited study participants from the audience of a science museum, standing in for a broader group of people who use machine translations. This sample allowed them to tap into a “large and diverse population” (Xiao et al. 2025, p. 33997) but also came with constraints as “museum visitors who choose to engage with a scientific study are not necessarily representative of the general population and may scrutinize translations more carefully than typical users” (Xiao et al. 2025, p. 34005).

Practical considerations such as the cost, speed, and ease of recruiting shape who is engaged as trust representatives. Overall, the TAI team selects and engages the trust representatives in different ways, depending on context, access, and available resources. The team must use participatory methods to elicit input and feedback from the representatives on what constitutes (warranted) trust in and (well-calibrated) trustworthiness for AI. But engaging trust representatives also allows TAI researchers to interact with their trust public, build relationships of care and empathy, and align values and expectations. Consequently, participatory methods in TAI research are not only a tool to elicit information from a target audience but also a way of *creating and nourishing* trust relationships between researchers and others. In the process of participatory research, TAI researchers must themselves trust the information and feedback they receive and believe that trust representatives act as good-faithed collaborators.

## 9.7 Trust Intermediaries & Trusted Institutions

How trust representatives are recruited and engaged not only shapes research results but also influences who the research works for or whose trust it can (potentially) gain. One way to gain legitimate representation for a scattered and broad public may be to use *trust intermediaries*, and particularly *trusted institutions*, who represent the interests of a public in an accountable and systematic way. For example, the copyright project we discussed earlier (Moayeri et al. 2025) sought to protect artists’ interests against AI via the law as a trusted institution. By supporting legal recourse and argument, the project took the law as an appropriate avenue to protect a trust public’s interest. The project engaged the trust intermediary of the law by consulting legal literature and precedent and including a legal expert on the team.

Ideally, trust intermediaries bring specialized expertise *and* knowledge of a trust public’s experience. For example, the self-driving car project relied on governmental transportation and traffic agencies to provide insights and data for traffic concerns, behaviors, and safety considerations. The project tested its algorithm on “a real dataset provided by the National Highway Traffic Safety Administration,” an agency that is part of the US Department of Transportation (DoT) (Tabrizian et al. 2024, p. 1). The project also relied on another DoT dataset to “ensure the algorithm is capable of tackling real-world challenges” and learn about real world traffic demands (Tabrizian et al. 2024, p. 5; 2026, p. 35568). Finally, it relied on information from the DoT to define its initial problem space (Tabrizian et al. 2026, p. 35563). The DoT acted as a trust intermediary for the trust public of drivers and passengers and brought to the project technical know-how *and* knowledge of traffic participants’ needs. As a trusted institution, the DoT can evaluate self-driving car algorithms for the public. Consequently, chains of trust may form around trust intermediaries or trusted institutions. A public may trust intermediaries who, in turn, trust institutions that verify the trustworthiness of a technology. TAI projects may consider how representatives, intermediaries, and institutions relate to one another within *chains of trust*.

Outside observers and members of the public can relate differently to trust representatives, depending on whether they see them as speaking to their interests and values. Whether members of a public see trust representatives as *trust fiduciaries* who legitimately speak for them and understand their perspective, or as *trust gatekeepers* who illegitimately speak on their behalf and exclude their voice, will depend on their own trust relationship to these representatives. A *trust fiduciary* makes decisions in alignment with the interests and well-being of the trust public, can understand this public, and is trusted by them. Parties who make trust decisions for a public without being trusted by them or able to account appropriately for their interests and well-being may act as *trust gatekeepers*. We highlight that engaging institutionalized trust intermediaries, such as NGOs, can provide a representative way to engage trust publics. Engaging trusted intermediaries may be more informative and more responsive to certain trust proxies than recruiting crowd-workers or surveying a university’s student base.

# 10 DISCUSSION & CONCLUSION

Our paper proposes an approach to trustworthy AI as *the socio-technical practice of actively and responsibly assessing and designing relationships of trust and control that form around AI technologies*. Understanding trustworthy AI as facilitating and designing trust relationships around AI allows us to account for the variety of socio-technical practices and perspectives that characterize TAI as a field. Our work builds on previous work which highlights that AI trustworthiness is inherently perceptual and contextual. We add that AI trustworthiness is also *relational and interactional*. When someone assesses someone’s trustworthiness and decides to trust, or put oversight mechanisms into place, relationships of trust and control between different parties are established. Trust decisions are not just shaped by dispositional and contextual factors but also influenced by interactions that communicate trustworthiness and its limits. A comprehensive account of trustworthiness tells us that trust is not only about competence and reliability but also about moral and affective relations. Illustrating such a comprehensive account with the map we have proposed can enable AI researchers to explain not only ability and reliability, but affective and normative dimensions of their trust-building efforts. Our approach avoids conceptualizing trustworthy AI by a set of criteria or variables that are not conceptually or sociologically tied back to what it means to be trustworthy. As we have argued, “ethical” and “trustworthy” do not mean the same and there are important things to be lost when they are used interchangeably. Analyzing and accounting for AI (research) practices through the lens of trust and trustworthiness helps us understand not only how risks and vulnerabilities emerge for different people and groups in the context of AI but also how these risks can be mitigated through relations and actions of care and empathy that align interests and values between trusted and trusting parties. “Trustworthiness” may be less normatively absolute than “ethical” because it does not focus on what is ‘objectively’ good or bad but on the norms, commitments, and expectations that govern behaviors and interactions and on the moral and emotional relationships between different parties.

We proposed a *trust map for AI (research)* that outlines the actors – institutions, people, and things – involved in TAI efforts and the practices they employ. Our future work will validate and further develop the map’s different elements. But the map already provides a shared vocabulary for researchers in the field while allowing for project diversity. We hope that our map can be useful for researchers who would like to clarify their assumptions about trust and trustworthiness and account for the relations that underpin them. Making visible the relations, practices, and chains of trust that stand behind a TAI effort allows us to understand how people can meaningfully trust an AI system or application. Moreover, this approach avoids “trust washing” and enables different stakeholders to calibrate appropriate (dis)trust in an AI system or application. When deciding whether to trust an AI, an outside stakeholder can look at their relation to a project’s trust map and ask: Does the trust context mirror the context in which I am interacting with the technology? Am I aligned with the trust public? Do I believe the trust representatives act as trust fiduciaries? Do the trust proxies seem like good criteria for trustworthiness to me? Mapping thick descriptions of trust and trustworthiness can help reconcile the impossible-seeming challenge of defining trustworthy AI with the work and practices of AI research communities.

# ACKNOWLEDGEMENTS

We would like to thank Susan Aaronson, Marine Carpuat, Mazda Moayeri, Tin Trung Nguyen, Huaishu Peng, Amin Tabrizian, and Ryan Watkins for taking the time to speak with us about their projects and providing feedback on our interpretation of their projects for an earlier version of this work. These conversations were crucial for the development of the framework. We would also like to extend a special thank you to Neeti Sanyal and Darren Cambridge who provided very insightful feedback and comments on earlier versions of this work.

# COMPETING INTERESTS

The authors declare that they have no competing interests pertinent to the subject matter of this work.

# FUNDING

This material is based on work supported in part by the Institute for Trustworthy AI in Law and Society (TRAILS), which is supported by the National Science Foundation under Award No. 2229885. Any opinions, findings, and conclusions or recommendations expressed in this material are those of the author(s) and do not necessarily reflect the views of the National Science Foundation or the National Institute of Standards and Technology.

# AI USE

The first author used Google Workspace with Gemini to format (human-selected) references and suggest several edits for language precision in the final manuscript. All AI suggestions were reviewed and revised by the authors.

# REFERENCES

Aaronson SA, Moreno M (2025) *Public concerns about AI: are getting lost in translation*. CIGI Papers No. 342, Centre for International Governance Innovation (CIGI), Waterloo, ON. https://hdl.handle.net/10419/337186

ACM (2026) Conference on Trustworthy and Responsible AI and Computing Systems (March 7th–9th). Washington, DC, USA. https://eigtrust.acm.org/trust2027/

ACM Journal on Responsible Computing (2025) Call for papers: Special Issue on Trustworthy AI and Autonomous Systems. https://dl.acm.org/pb-assets/static_journal_pages/jrc/pdf/ACM-JRC-CfP-Trustworthy-AI-Autonomous-Systems-1746733401740.pdf

Afroogh S, Akbari A, Malone E, Kargar M, Alambeigi H (2024) Trust in AI: Progress, challenges, and future directions. Hum Soc Sci Commun 11(1):1568. https://doi.org/10.1057/s41599-024-04044-8

AI HLEG (2019) Ethics guidelines for trustworthy AI. European Commission. https://ec.europa.eu/digital-single-market/en/high-level-expert-group-artificial-intelligence

AI HLEG (2020) Assessment list for trustworthy artificial intelligence (ALTAI). European Commission. https://digital-strategy.ec.europa.eu/en/library/assessment-list-trustworthy-artificial-intelligence-altai-self-assessment

Alcaras G, Ricci D (2025) Configuration work: Four consequences of LLMs-in-use. arXiv:2512.19189 [cs.CY]. https://doi.org/10.48550/arXiv.2512.19189

Ananthram A, Stengel-Eskin E, Bansal M, McKeown K (2025) See it from my perspective: how language affects cultural bias in image understanding. In: Yue Y, Garg A, Peng N, Sha F, Yu R (eds) *International Conference on Learning Representations (ICLR 2025)*. https://doi.org/10.48550/arXiv.2406.11665

Anthony A, Sharma L, Noor E (2024) Advancing a more global agenda for trustworthy artificial intelligence. Carnegie Endowment for International Peace. https://carnegieendowment.org/research/2024/04/advancing-a-more-global-agenda-for-trustworthy-artificial-intelligence

Arrow KJ (1963) Uncertainty and the welfare economics of medical care. Am Econ Rev 53(5):941–973.

Baas M, Van Voorst R (2026) The magic of AI: Unveiling the sociopolitical implications of belief in artificial intelligence. Anthropol Theory 26(3):243–259. https://doi.org/10.1177/14634996261470781

Baier A (1986) Trust and antitrust. Ethics 96(2):231–260. https://doi.org/10.1086/292745

Bareis J (2024) The trustification of AI. Disclosing the bridging pillars that tie trust and AI together. Big Data Soc 11(2). https://doi.org/10.1177/20539517241249430

Baxter G, Sommerville I (2011) Socio-technical systems: From design methods to systems engineering. Interact Comput 23(1):4–17. https://doi.org/10.1016/j.intcom.2010.07.003

Beauchamp TL, Childress JF (2026) Principles of biomedical ethics, 9th edn. Oxford University Press, Oxford.

Bender EM, Gebru T, McMillan-Major A, Shmitchell S (2021) On the dangers of stochastic parrots: Can language models be too big? 🦜. In: Proceedings of the 2021 ACM Conference on Fairness, Accountability, and Transparency, pp 610–623. https://doi.org/10.1145/3442188.3445922

Bietti E (2020) From ethics washing to ethics bashing: A view on tech ethics from within moral philosophy. In: Proceedings of the 2020 Conference on Fairness, Accountability, and Transparency, pp 210–219. https://doi.org/10.1145/3351095.3372860

Botsman R (2017) Who can you trust? How technology brought us together and might drive us apart. PublicAffairs, New York.

Braun M, Bleher H, Hummel P (2021) A leap of faith: Is there a formula for “Trustworthy” AI? Hastings Cent Rep 51(3):17–22. https://doi.org/10.1002/hast.1207

Broniatowski DA, Joubin AA, Aaronson SA, Yang YT, Sikka N, Abroms LC, Zirikly A, Szajnfarber Z (2026) The epistemologies of trust: Conflicting worldviews in the “Trustworthy AI” discourse. AI Ethics 6(260):1–8. https://doi.org/10.1007/s43681-026-01087-2

Buolamwini J, Gebru T (2018) Gender shades: intersectional accuracy disparities in commercial gender classification. In: Friedler SA, Wilson C (eds) *Proceedings of the 1st Conference on Fairness, Accountability and Transparency*, *Proceedings of Machine Learning Research*, vol 81. PMLR, pp 77–91. https://proceedings.mlr.press/v81/buolamwini18a.html

Chung H-F, Da Mota M, Donia J, Gentile D, Hazzard C, Huang L, Katz R, Sarkar A (2026) Trust in human–artificial intelligence interactions: A multidisciplinary approach. Schwartz Reisman Institute for Technology and Society.

Coeckelbergh M (2012) Can we trust robots? Ethics Inf Technol 14(1):53–60. https://doi.org/10.1007/s10676-011-9279-1

Cook KS, Santana JJ (2020) Trust: Perspectives in sociology. In: Simon J (ed) The Routledge handbook of trust and philosophy. Routledge, New York, pp 189–204. https://doi.org/10.4324/9781315542294

Domínguez Hernández A, Ramokapane KM, Das Chowdhury P, Michalec O, Johnstone E, Godwin E, Cork AG, Rashid A (2023) Co-creating a transdisciplinary map of technology-mediated harms, risks and vulnerabilities: challenges, ambivalences and opportunities. Proc ACM Hum-Comput Interact 7(CSCW2):330:1–330:21. https://doi.org/10.1145/3610179

Dosilovic FK, Brcic M, Hlupic N (2018) Explainable artificial intelligence: A survey. In: 41st International Convention on Information and Communication Technology, Electronics and Microelectronics (MIPRO 2018), pp 0210–0215. https://doi.org/10.23919/MIPRO.2018.8400040

Durán JM, Pozzi G (2025) Trust and Trustworthiness in AI. Philos Technol 38(1):16. https://doi.org/10.1007/s13347-025-00843-2

Everett JAC, Claessens S, Knöchel T-D, Reinecke MG (2026) Principles for understanding trust in artificial intelligence. Nat Rev Psychol 5(6):388–401. https://doi.org/10.1038/s44159-026-00562-1

Fan W, Zhao S, Tang J (2025) Introduction for the special issue on trustworthy artificial intelligence. ACM Trans Knowl Discov Data 19(2):39. https://doi.org/10.1145/3712184

Floridi L, Cowls J (2019) A unified framework of five principles for AI in society. Harv Data Sci Rev 1(1). https://doi.org/10.1162/99608f92.8cd550d1

Freiman O (2023) Making sense of the conceptual nonsense ‘trustworthy AI.’ AI Ethics 3(4):1351–1360. https://doi.org/10.1007/s43681-022-00241-w

Friedman B, Hendy DG (2019) Value Sensitive Design—Shaping Technology with Moral Imagination. MIT Press, Cambridge.

German Aerospace Center (DLR) (n.d.) SUMO User Documentation. https://sumo.dlr.de/docs/index.html. Accessed 18 Nov 2026.

Gille F, Jobin A, Ienca M (2020) What we talk about when we talk about trust: Theory of trust for AI in healthcare. Intell Med 1–2:100001. https://doi.org/10.1016/j.ibmed.2020.100001

Glikson E, Woolley AW (2020) Human trust in artificial intelligence: Review of empirical research. Acad Manag Ann 14(2):627–660. https://doi.org/10.5465/annals.2018.0057

Hawley K (2014) Trust, distrust and commitment. Noûs 48(1):1–20. https://doi.org/10.1111/nous.12000

Hoff KA, Bashir M (2015) Trust in automation: Integrating empirical evidence on factors that influence trust. Hum Factors 57(3):407–434. https://doi.org/10.1177/0018720814547570

ISO (2020) Overview of trustworthiness in artificial intelligence (ISO/IEC TR 24028; 1st edn). https://www.iso.org/standard/77608.html

Jacobs AZ, Wallach H (2021) Measurement and fairness. In: Proceedings of the 2021 ACM Conference on Fairness, Accountability, and Transparency, pp 375–385. https://doi.org/10.1145/3442188.3445901

Jacobs M (2021) How implicit assumptions on the nature of trust shape the understanding of the Blockchain technology. Philos Technol 34(3):573–587. https://doi.org/10.1007/s13347-020-00410-x

Jacovi A, Marasović A, Miller T, Goldberg Y (2021) Formalizing trust in artificial intelligence: Prerequisites, causes and goals of human trust in AI. In: Proceedings of the 2021 ACM Conference on Fairness, Accountability, and Transparency, pp 624–635. https://doi.org/10.1145/3442188.3445923

Jamali L (2025) Meta covered up potential child harms, whistleblowers claim. BBC News (September 10). https://www.bbc.com/news/articles/c5y8x3md05no

Jobin A, Ienca M, Vayena E (2019) The global landscape of AI ethics guidelines. Nat Mach Intell 1:389–399. https://doi.org/10.1038/s42256-019-0088-2

John DL, See KA (2004) Trust in automation: Designing for appropriate reliance. Hum Factors 46(1):50–80. https://doi.org/10.1518/hfes.46.1.50_30392

Jones K (1996) Trust as an affective attitude. Ethics 107(1):4–25. https://doi.org/10.1086/233694

Jones K (2012) Trustworthiness. Ethics 123(1):61–85. https://doi.org/10.1086/667838

Kameswaran V, Hong V, Clark J, Hou Y, Daumé H III, Shilton K (2026) Surveilling suitability: How AI hiring interviews impact job seekers with disabilities. In: Proceedings of the 2026 CHI Conference on Human Factors in Computing Systems (CHI '26), April 13–17, 2026, Barcelona, Spain. ACM, New York, pp 1–16. https://doi.org/10.1145/3772318.3791516

Kaur D, Uslu S, Rittichier KJ, Durresi A (2023) Trustworthy artificial intelligence: A review. ACM Comput Surv 55(2):3:1-38. https://doi.org/10.1145/3491209

Kemmerzell N, Schreiner A, Khalid H, Schalk M, Bordoli L (2025) Towards a better understanding of evaluating trustworthiness in AI systems. ACM Comput Surv 57(9):218:1-38. https://doi.org/10.1145/3721976

Landes E, Claessens S, Everett JAC (2026) Trust in AI is not a conceptual confusion. Preprint. https://philpapers.org/rec/LANTIA-8

Laux J (2024) Institutionalised distrust and human oversight of artificial intelligence: Towards a democratic design of AI governance under the European Union AI Act. AI SOC 39(6):2853–2866. https://doi.org/10.1007/s00146-023-01777-z

Lee J, Moray N (1992) Trust, control strategies and allocation of function in human-machine systems. Ergonomics 35(10):1243–1270. https://doi.org/10.1080/00140139208967392

Lewis PR, Marsh S (2022) What is it like to trust a rock? A functionalist perspective on trust and trustworthiness in artificial intelligence. Cogn Syst Res 72:33–49. https://doi.org/10.1016/j.cogsys.2021.11.001

Li B, Qi P, Liu B, Di S, Liu J, Pei J, Yi J, Zhou B (2023) Trustworthy AI: From principles to practices. ACM Comput Surv 55(9):177:1-46. https://doi.org/10.1145/3555803

Liu H, Wang Y, Fan W, Liu X, Li Y, Jain S, Liu Y, Jain A, Tang J (2023) Trustworthy AI: A computational perspective. ACM Trans Intell Syst Technol 14(1):1–59. https://doi.org/10.1145/3546872

Luhmann N (1979) Trust and power. John Wiley & Sons, Chichester.

Mayer RC, Davis JH, Schoorman DF (1995) An integrative model of organizational trust. Acad Manag Rev 20(3):709–734. https://doi.org/10.2307/258792

Mcclain C, Kennedy B, Gottfried J, Anderson M, Pasquini G (2025) How the U.S. public and AI experts view artificial intelligence. Pew Research Center. https://www.pewresearch.org/internet/2025/04/03/how-the-us-public-and-ai-experts-view-artificial-intelligence/

McKnight DH, Chervany NL (2000) What is trust? A conceptual analysis and an interdisciplinary model (Pt. 382). AMCIS 2000 Proceedings, pp 827–833. https://aisel.aisnet.org/amcis2000/382

McLeod C (2023) Trust. In: Zalta EN, Nodelman U (eds) The Stanford Encyclopedia of Philosophy (Fall 2023 edn). Metaphysics Research Lab, Stanford University. https://plato.stanford.edu/archives/fall2023/entries/trust/

Metzinger T (2019) EU guidelines: Ethics washing made in Europe. Tagesspiegel. https://www.tagesspiegel.de/politik/ethics-washing-made-in-europe-5937028.html

Moayeri M, Balasubramanian S, Basu S, Kattakinda P, Chegini A, Brauneis R, Feizi S (2025) Rethinking artistic copyright infringements in the era of text-to-image generative models. In: International Conference on Learning Representations (ICLR 2025), pp 40082–40115. https://openreview.net/forum?id=0OTVNEm9N4

Mumford E (2006) The story of socio-technical design: Reflections on its successes, failures and potential. Inf Syst J 16(4):317–342. https://doi.org/10.1111/j.1365-2575.2006.00221.x

Nguyen TT, Xu J, Che Z, Nguyen-Le P-A, Dandamudi R, Braman D, Huang F, Iii HD, Jelveh Z (2025) Effort-aware fairness: Incorporating a philosophy-informed, human-centered notion of effort into algorithmic fairness metrics. In: Proceedings of the Eighth AAAI/ACM Conference on AI, Ethics, and Society (AIES 2025) 8(2):1875–1887. https://doi.org/10.1609/aies.v8i2.36681

Nickel PJ, Frank L (2020) Trust in medicine. In: Simon J (ed) The Routledge handbook of trust and philosophy. Routledge, New York, pp 367–377. https://doi.org/10.4324/9781315542294

Nickel PJ, Franssen M, Kroes P (2010) Can we make sense of the notion of trustworthy technology? Knowl Technol Policy 23(3):429–444. https://doi.org/10.1007/s12130-010-9124-6

NIST (2023a) Artificial Intelligence Risk Management Framework (AI RMF 1.0). National Institute of Standards and Technology (U.S.), NIST AI 100-1. https://doi.org/10.6028/NIST.AI.100-1

NIST (2023b) AI RMF playbook. National Institute of Standards and Technology (U.S.). https://airc.nist.gov/AI_RMF_Knowledge_Base/Playbook

O’Neill O (2020) Questioning trust. In: Simon J (ed) The Routledge handbook of trust and philosophy. Routledge, New York, pp 17–27. https://doi.org/10.4324/9781315542294

Nooteboom B (2007) Social capital, institutions and trust. Rev Soc Econ 65(1):29–53. https://doi.org/10.1080/00346760601132154

Sutrop M (2019) Should we trust artificial intelligence? Trames J Hum Soc Sci 23(4):499–522. https://doi.org/10.3176/tr.2019.4.07

Pava JN, Meinhardt C, Badi Uz Zaman H, Friedman T, Truong ST, Zhang D, Cryst E, Marivate V, Koyejo S (2025) Mind the (language) gap: mapping the challenges of LLM development in low-resource language contexts. White paper, Stanford Institute for Human-Centered Artificial Intelligence (HAI). https://hai.stanford.edu/policy/mind-the-language-gap-mapping-the-challenges-of-llm-development-in-low-resource-language-contexts

Pieters W (2011) Explanation and trust: What to tell the user in security and AI? Ethics Inf Technol 13(1):53–64. https://doi.org/10.1007/s10676-010-9253-3

Pine KH, Liboiron M (2015) The politics of measurement and action. In: Proceedings of the 33rd Annual ACM Conference on Human Factors in Computing Systems, pp 3147–3156. https://doi.org/10.1145/2702123.2702298

OECD (2025) Recommendation of the Council on Artificial Intelligence (OECD/LEGAL/0449). https://legalinstruments.oecd.org/en/instruments/oecd-legal-0449

Regona M, Yigitcanlar T, Hon C, Teo M (2026) Building trust in artificial intelligence: A systematic review through the lens of trust theory. ACM Comput Surv 58(9):220:1-39. https://doi.org/10.1145/3789256

Rieder G, Simon J, Wong P-H (2021) Mapping the stony road toward trustworthy AI: Expectations, problems, conundrums. In: Pelillo M, Scantamburlo T (eds) Machines We Trust: Perspectives on Dependable AI. MIT Press, Cambridge. http://dx.doi.org/10.2139/ssrn.3717451

Rousseau DM, Sitkin SB, Burt RS, Camerer C (1998) Not so different after all: A cross-discipline view of trust. Acad Manag Rev 23(3):393–404. https://doi.org/10.5465/amr.1998.926617

Ryan M (2020) In AI we trust: Ethics, artificial intelligence, and reliability. Sci Eng Ethics 26(5):2749–2767. https://doi.org/10.1007/s11948-020-00228-y

Schlicker N, Langer M (2021) Towards warranted trust: A model on the relation between actual and perceived system trustworthiness. In: Mensch und Computer 2021, pp 325–329. https://doi.org/10.1145/3473856.3474018

Schneier B (2025) AI and trust. Commun ACM 68(8):29–33. https://doi.org/10.1145/3737610

Shapiro SP (1987) The social control of impersonal trust. Am J Sociol 93(3):623–658. https://www.jstor.org/stable/2780293

Siau KL, Wang W (2018) Building trust in artificial intelligence, machine learning, and robotics supply chain management view project. Cutter Bus Technol J 31(2):47–53. https://www.researchgate.net/publication/324006061_Building_Trust_in_Artificial_Intelligence_Machine_Learning_and_Robotics

Simon J (2020) Introduction. In: Simon J (ed) The Routledge handbook of trust and philosophy. Routledge, pp 1–14. https://doi.org/10.4324/9781315542294

Six F, Nooteboom B, Hoogendoorn A (2010) Actions that build interpersonal trust: A relational signalling perspective. Rev Soc Econ 68(3):285–315. https://doi.org/10.1080/00346760902756487

Stamboliev E, Christiaens T (2024) How empty is Trustworthy AI? A discourse analysis of the Ethics Guidelines of Trustworthy AI. Crit Policy Stud 1–18. https://doi.org/10.1080/19460171.2024.2315431

Suchman L (2023) The uncontroversial ‘thingness’ of AI. Big Data Soc 10(2):20539517231206794. https://doi.org/10.1177/20539517231206794

Sutrop M (2019) Should we trust artificial intelligence? Trames J Hum Soc Sci 23(4):499–522. https://doi.org/10.3176/tr.2019.4.07

Sztompka P (1997) Trust, distrust and the paradox of democracy. WZB Discussion Paper P 97-003. https://hdl.handle.net/10419/50255

Tabrizian A, Huang Z, Aziz A, Wei P (2024) Reinforcement learning with latent state inference for autonomous on-ramp merging under observation delay. arXiv:2403.11852. https://doi.org/10.48550/arXiv.2403.11852

Tabrizian A, Huang Z, Aziz A, Wei P (2026) Delay-aware reinforcement learning for highway on-ramp merging under stochastic communication latency. IEEE Internet Things J 13(16):35563–35573. https://doi.org/10.1109/JIOT.2026.3697598

Tangermann V (2025) The tech industry has a dirty secret: The more people learn about AI, the less they trust it. Futurism. https://futurism.com/more-people-learn-ai-trust

Teach Anything (2026). https://www.teachanything.ai/

Tomsett R, Preece A, Braines D, Cerutti F, Chakraborty S, Srivastava M, Pearson G, Kaplan L (2020) Rapid trust calibration through interpretable and uncertainty-aware AI. Patterns 1(4):100049. https://doi.org/10.1016/j.patter.2020.100049

Wagner B (2018) Ethics as an escape from regulation. From “ethics-washing” to ethics-shopping? In: Bayamlioglu E, Baraliuc I, Janssens LAW, Hildebrandt M (eds) Being Profiled: Cogitas Ergo Sum. 10 Years of ‘Profiling the European Citizen‘. Amsterdam University Press, Amsterdam, pp 84–89. https://doi.org/10.1515/9789048550180-016

Wirz CD, Demuth JL, Bostrom A, Cains MG, Ebert-Uphoff I, Gagne DJ, Schumacher A, McGovern A, Madlambayan D (2025) (Re)Conceptualizing trustworthy AI: A foundation for change. Artif Intell 342:104309. https://doi.org/10.1016/j.artint.2025.104309

Wischnewski M, Krämer N, Müller E (2023) Measuring and understanding trust calibrations for automated systems: A survey of the state-of-the-art and future directions. In: Proceedings of the 2023 CHI Conference on Human Factors in Computing Systems, pp 1–16. https://doi.org/10.1145/3544548.3581197

Wong P-H (2023) Confucian ‘Trustworthy AI’: Diversifying a keyword in the ethics and governance of AI. In: Checketts L, Chan BSB (eds) Social and Ethical Considerations of AI in East Asia and Beyond. Springer, Cham, pp 3–14. https://doi.org/10.1007/978-3-031-77857-5_1

Xiao Y, Zhang Y, Ki D, Martindale MJ, Vaughn C, Gao G, Carpuat M (2025) Toward machine translation literacy: How lay users perceive and rely on imperfect translations. In: Proceedings of the 2025 Conference on Empirical Methods in Natural Language Processing, pp 33997–34014. https://aclanthology.org/2025.emnlp-main.1725/

Zhang Y, Liao QV, Bellamy RKE (2020) Effect of confidence and explanation on accuracy and trust calibration in AI-assisted decision making. In: Proceedings of the 2020 Conference on Fairness, Accountability, and Transparency, pp 295–305. https://doi.org/10.1145/3351095.3372852

Zhou R, Wan G, Gabriel S, Li S, Gates AJ, Sap M, Hartvigsen T (2025) Disparities in LLM reasoning accuracy and explanations: a case study on African American English. arXiv preprint arXiv:2503.04099 [cs.CL]. https://doi.org/10.48550/arXiv.2503.04099